%% file: main.tex
\documentclass[10pt,conference]{IEEEtran}
\usepackage[T1]{fontenc}
\usepackage{amsmath,amssymb,tabularx,booktabs,multirow}
\usepackage{graphicx,xcolor}
\usepackage[caption=false,font=footnotesize]{subfig} \usepackage{cite}
\usepackage[hidelinks]{hyperref}
\usepackage{url}
\hypersetup{pdfauthor={},pdfsubject={},pdfkeywords={}}
\makeatletter
\def\ps@IEEEtitlepagestyle{%
  \def\@oddhead{\hfil\footnotesize\itshape Accepted at the 34th IEEE International Conference on Software Analysis, Evolution, and Reengineering (SANER 2027), Agentic AI4SE Track.\hfil}%
  \let\@evenhead\@oddhead
  \def\@oddfoot{\parbox{\textwidth}{%
    \normalfont\footnotesize
    \hrule height 0.3pt\vspace{4pt}%
    \textcopyright{} 2027 IEEE. Personal use of this material is permitted. Permission from IEEE must be obtained for all other uses, in any current or future media, including reprinting/republishing this material for advertising or promotional purposes, creating new collective works, for resale or redistribution to servers or lists, or reuse of any copyrighted component of this work in other works.}}%
  \let\@evenfoot\@oddfoot}
\makeatother
\begin{document}
\title{
Facts, Guidance, Execution: What an LLM Needs to Find Behavioral Inconsistencies in State Machine }
\input{authors}
\maketitle
\renewcommand{\abstractname}{
Abstract }
\begin{abstract}
\input{sections/00-abstract.en}
\end{abstract}
\IEEEpeerreviewmaketitle
\input{sections/01-introduction.en}
\input{sections/02-problem-definition.en}
\input{sections/03-method.en}
\input{sections/04-related-work.en}
\input{sections/05-study-design.en}
\input{sections/06-results.en}
\input{sections/07-discussion.en}
\input{sections/08-threats.en}
\input{sections/09-conclusion.en}
\input{sections/10-data-availability.en}
\renewcommand{\refname}{
References }
\bibliographystyle{IEEEtran}
\bibliography{references}
\end{document}

%% file: authors.tex
\newif\ifdoubleanonymoussubmission \doubleanonymoussubmissionfalse

\ifdoubleanonymoussubmission \author{} \else \author{ \IEEEauthorblockN{Shaoang Zhang} \IEEEauthorblockA{\textit{Beihang University}\\ Beijing, China\\ hansbug@buaa.edu.cn} \and \IEEEauthorblockN{Ji Wu} \IEEEauthorblockA{\textit{Beihang University}\\ Beijing, China\\ wuji@buaa.edu.cn} \and \IEEEauthorblockN{Jiuhui Ding} \IEEEauthorblockA{\textit{Beihang University}\\ Beijing, China\\ bz2406402@buaa.edu.cn}} \fi

%% file: sections/00-abstract.en.tex
Engineers construct state machine models from textual business descriptions. Unclear descriptions or misunderstandings may cause inconsistencies between a model and its description. We focus on behavior within a single region, where a large language model (LLM) may miss inconsistencies across transitions when directly comparing a model with its description. We propose iFAGE (inconsistency uncovering with FActs, Guidance, and Execution), an agent harness that supports LLMs in discovering behavioral inconsistencies in state machines through facts, guidance, and execution. Through model analysis, iFAGE provides the LLM with explicit facts about states, transitions, and path relations. It then guides the LLM with rules for generating structural and behavioral candidates separately and uses the results of applicable checks to support semantic review and report selection. Based on the publicly available data set, we evaluate iFAGE using four LLMs on 54 description--state machine pairs. Compared with the baseline of direct discovery by the same LLM, iFAGE increases the overall recall by 19.08--21.15\% on all four LLMs, the L2 recall by 24.79--42.74\%, and precision by 7.02--25.55\% on three of them. The ablation experiments show that facts enable LLMs to propose candidates involving cross-transition relations, guidance keeps local-relation issues from being lost and intercepts incorrect statements about the model, and execution feedback filters out reports with a higher error rate.

%% file: sections/01-introduction.en.tex
\section{
Introduction }\label{sec:b005}

During software requirements analysis and design, engineers often use state diagrams to construct state machine models of the behavior specified in natural-language business descriptions~\cite{uml_survey}.

Unclear business descriptions, misunderstandings of the specified business, or inappropriate modeling strategies would lead to inconsistencies between a state machine model and its corresponding business description~\cite{kamsties2005,lange2006}. Such inconsistencies are present in LLM-generated state machine models as well~\cite{wang2025}. If these inconsistencies are not discovered and repaired, they can propagate to subsequent development activities and increase engineering costs significantly~\cite{boehm_basili}. We also use issue to refer to such inconsistency in this paper.

Discovering inconsistencies between a business description and the corresponding state machine model requires extracting the expressions present in both, and then matching them to find the differences. Missing or inconsistently defined model elements, such as states or transitions, can be discovered by comparing the elements and relations extracted from both sides. Behavioral inconsistencies, however, may escape such comparisons. Detecting them requires static or dynamic reasoning, or both, about whether the model behaves as described. In addition, the variables in a state machine might change their values at run time and therefore affect the subsequent transitions, which makes discovering behavioral inconsistencies much harder than identifying the inconsistencies of model elements and their relations.

Manual review is a typical way to discover the behavioral inconsistencies. It requires considerable experience and effort to match model elements with the business description and identify missing or conflicting correspondences. Simulation and formal verification are more cost effective ways to find behavioral inconsistencies by executing and formally solving the state machine model with given business scenario or behavioral properties~\cite{sismic,baier_katoen}. The major difficulty of applying simulation or formal verification lies in the coarse-grained and imprecise expression of behavioral semantics in business description.

Large language models (LLMs) offer a fully automated way to extract relevant information from both business description and state machine model, and to discover inconsistencies by reasoning. However, directly asking an LLM to compare a business description with its corresponding state machine model has two limitations. First, without semantic guidance, an LLM tends to focus on surface features such as mismatched names or missing elements and may overlook behavioral relations across transitions. Second, a business description and a state machine model express behavior in fundamentally different ways. An LLM may struggle to align the two representations and to check a suspected inconsistency against the model as a whole.

We focus on inconsistencies within a single region, including those that arise from the combined effects of several transitions. We classify the issues with the Level of Inconsistency (L) by borrowing from UML consistency research and the distinction between state and path properties in model checking~\cite{torre,knapp,baier_katoen}. An element-wise or surface-alignment issue (L0) refers to a mismatch between a single model element and the corresponding description, such as a state, transition, or event that is explicitly specified in business description but missing in state machine, or vice versa, or a model element that violates some UML validation rules, e.g., an initial transition with a trigger event. A structural or local-state issue (L1) refers to a relation among states, transitions, trigger events, guard conditions, and actions in state machine model that is inconsistent with business description. If a behavioral or global issue (L2) is present in a state machine model, there is at least one sequence of events and a common start state with which inconsistent effects can be derived from the state machine model and business description, such as transferring to a different state, failing to reach a required state, or going with different sequence of transitions. 

Within a region, we classify issues by whether the violated requirement concerns a single element (L0), a local relation (L1), or the effect of an event sequence (L2). For example, failure to return to Idle as required after stopping is an L2 issue even if local evidence reveals it. Compared with L1 and L0 issues, L2 issues are usually more difficult to uncover because checking behavioral effects often involves multiple states, transitions and actions. However, the information for checking L0 and L1 issues is helpful in uncovering L2 issues. Current practices of using LLMs to discover such inconsistencies focus on L0 and L1 issues. Li and Zheng use an LLM-assisted, test-driven framework to check whether actions in state machine model correspond to steps in use-case specification and whether their relative order is consistent~\cite{li_zheng}. The state consistency rules used do not further check how guard conditions and variable updates affect triggering of transitions, which are necessary to consider for discovering L2 issues.

Our goal is to help LLMs discover inconsistencies at all three levels, especially L2. To this end, we provide LLMs with precise facts from static model analysis, guide them in generating and filtering candidates, and use static checks and dynamic model execution to assess those candidates. Such an approach can be realized as an agent harness, i.e., the part of an LLM-based agent that supplies the LLM with context, tools, and feedback and controls the process~\cite{sweagent,wang2025agents}. We propose iFAGE (inconsistency uncovering with FActs, Guidance, and Execution), an agent harness that extracts states, transitions, and relations together with state reachability and transition paths for LLMs as facts through model analysis and cross-transition reasoning. Reachability of states and paths can serve for uncovering L2 issues, and paths in transitions with trigger events, guard conditions and effects would be checked in execution. Given these facts, iFAGE guides the LLM to compare the model's structure and behavioral effects with the business description to identify candidate inconsistencies, especially L2 issues. At last, in execution, the state machine model under check is transformed into an executable one and predefined checks are performed with graph analysis, simulations and model checking for candidates with applicable checks. The execution results are used to assist LLMs in semantic review. 

We evaluate iFAGE by using four LLMs on 54 pairs of business description and the corresponding state machine. The baseline is set as the issues uncovered by the same LLM directly from the description and model. The experiments were conducted to evaluate how iFAGE improves the performance of uncovering inconsistencies, especially L2 issues, over baselines in terms of precision and recall. The results show that iFAGE improves the L2 recall by 24.79--42.74\%, and the precision by 7.02--25.55\% on three of the LLMs. Removing facts brings recall back to the baseline level, removing guidance lowers L1 recall below the baseline and roughly quadruples the proportion of factual-error reports, and execution feedback leaves recall almost unchanged but improves precision. In our sample, as the number of transitions increased, baseline L2 and D2 recall fell, while iFAGE produced more correct reports.

We claim the following three contributions:

\begin{enumerate}
\item
\textbf{iFAGE is proposed to improve LLMs' effectiveness to discover inconsistencies, especially L2 issues, in state machine models. } iFAGE combines model analysis, model checking, and simulation to provide evidence for detecting inconsistencies at all three levels. It also evaluates witness completeness.
\item
\textbf{We implement iFAGE as a staged agent harness for inconsistency discovery. } It provides model facts, guides candidate generation and semantic review, and uses execution feedback to select reports. 
\item
\textbf{A data set with inconsistency annotations is open for evaluating state machine inconsistency discovery. } Building on the materials released by Wang et al.~\cite{wang2025}, we annotate 145 reference issues across 54 description--state machine pairs (hereafter, input pairs). The dataset serves as a benchmark for comparing methods for detecting inconsistencies in state machine models.
\end{enumerate}

%% file: sections/02-problem-definition.en.tex
\section{
Problem Definition }\label{sec:b016}

Given a natural-language business description $d$ and its corresponding state machine model $m$ (hereafter, the source model), the task is to discover inconsistencies between $d$ and $m$, especially L2 level ones, recorded in issue reports $\mathcal{R}$. Each report presents the evidence for the issue, including the relevant business description, the model elements involved, the model evidence used by the LLM under guidance, and any execution and check results. Let $\mathrm{Loc}(m)$ denote the set of model elements and $\mathrm{Span}(d)$ the set of text spans in the description. A report $r$ is represented as follows:

$r=(\varphi,\ \sigma,\ \Lambda,\ \beta,\ \omega)$, where $\sigma\subseteq\mathrm{Span}(d)$ and $\Lambda\subseteq\mathrm{Loc}(m)$.

$\varphi$ is the issue description, including the model property involved and what the denoted inconsistency is. $\sigma$ contains the description quotes supporting the issue description. $\Lambda$ contains the model elements involved. $\beta$ contains the relevant model evidence showing how the inconsistency arises. $\omega$ refers to the optional model execution and check results. When such results are absent, $\omega=\bot$.

Complete and valid information in a report is highly important for confirming and repairing the respective model issue, and is therefore also an important consideration for improving the quality of inconsistency discovery. To evaluate the completeness of information in an issue report, this paper introduces the Witness Completeness Level (W) to rank whether the model elements cited in a report really come from the source model and whether the records showing the presence of the issue are complete. W0 indicates that the model elements do not exist in the source model. W1 indicates that the model elements are from the source model but the check records are incomplete. W2 indicates that the inconsistent model elements are from the source model and the check results are complete. Witness Completeness Level does not determine whether the stated inconsistency holds. The ranking rules are given in Section~\ref{sec:b248}.

Based on the definition of an inconsistency report, the problem studied in this paper can be defined as a process that derives reports with given $d$ and $m$: $\{r=f_g(f_e(f_r(d,m,F,G),E),G)|r \in \mathcal{R}\}$, where $f_r(d,m,F,G)$ is a function, mainly realized with LLMs, that discovers candidate inconsistencies between the given $d$ and $m$ based on the facts $F$ (extracted from $m$) and $G$ (i.e., the guidance for checking the model from the perspectives of structure and behavior). Function $f_e$ further checks these candidate inconsistencies with the model execution results $E$. Function $f_g$ uses $G$ and $E$ to filter out some false-alarm candidate inconsistencies.

%% file: sections/03-method.en.tex
\section{
Method }\label{sec:b023}

\subsection{
Overall Approach }\label{sec:b024}

\begin{figure*}[!t]
\centering \makeatletter \let\Gread@transgrouptrue\Gread@transgroupfalse \makeatother \includegraphics[width=0.8\linewidth,height=0.85\textheight,keepaspectratio]{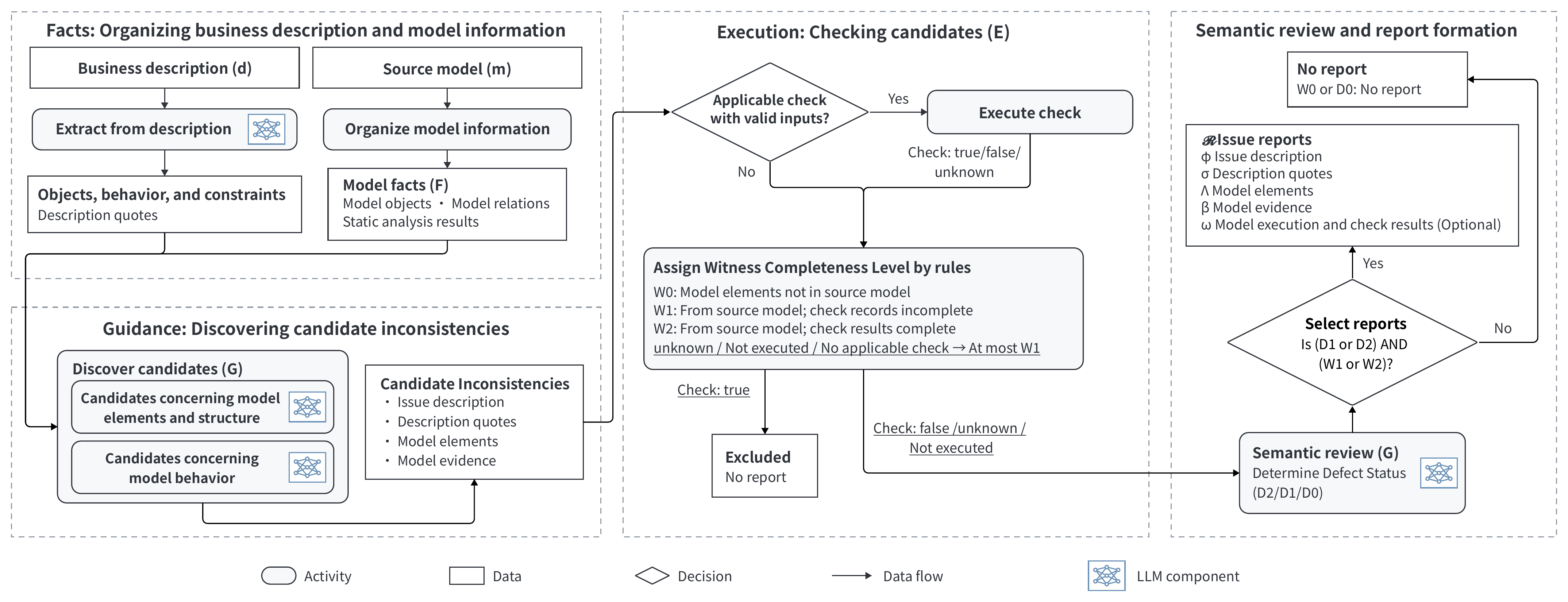}
\caption{
iFAGE: An agent harness for state machine inconsistency discovery. The business description and the model facts $F$ provide the basis for candidate discovery ($f_r$), and the results $E$ of executable checks support semantic review and report formation ($f_g$). }
\label{fig:method}
\end{figure*}

According to the problem definition, the process is realized with the agent harness iFAGE, as shown in Figure~\ref{fig:method}. It takes natural-language description $d$ and corresponding state machine $m$ as input, along the process to produce the issue reports $\mathcal{R}$ as output. The process has three progressive steps to introduce model facts $F$, checking guidance $G$, and execution results $E$. Since the states, transitions and events, etc., are present as scattered items in the source model file, LLM tends not to look deep into the cross-transition relations and global transition path, such as state reachability and states without outgoing transitions, etc.
 iFAGE, however, uses model analysis to provide them explicitly as facts to ensure LLM would not simply skip them over. Facts only state the elements and properties that the source model has, and do not determine whether these properties violate statements in $d$. iFAGE therefore guides LLM to examine the facts against $d$ and uncover candidate inconsistencies from two perspectives, model structure and behavioral effects, i.e., $f_r(d,m,F,G)$.

An LLM may raise a false alarm if it overlooks relevant model information or relies on local facts without checking them against the source model as a whole.
 Therefore, iFAGE executes applicable checks ($f_e$) on the candidates to yield the execution results $E$. Unlike fact extraction, a candidate check requires iFAGE to first identify the relevant objects and parameters in the source model $m$. The check result only indicates whether the checked model property holds or not. To evaluate whether a candidate is really an inconsistency, the check results would be passed to semantic review, which investigates them against business description $d$. A candidate is included in an inconsistency report only when semantic review finds clear support for it in $m$ and $d$. Finally, iFAGE checks the supporting evidence and filters out W0 reports. 

\subsection{
Facts: Organizing Business Description and Model Information }\label{sec:b032}

iFAGE uses LLM to extract relevant objects, behavior, and constraints from explicitly specified items (i.e. phrases or sentences) in business description $d$, retaining the corresponding description quotes as the basis for LLM to propose inconsistency candidates and identify the relevant objects.

Through model analysis, the model facts $F$ extracted mainly include the state hierarchy, initial entries, transitions, triggers, guards, and actions, together with three kinds of static analysis results: path relations (including state reachability from the initial entry, as well as reachability of the transitions triggered by each event), simple states (i.e., without substates)~\cite{uml251} that have no outgoing transitions, and composite state with/without unconditional initial entry~\cite{uml251}. For example, ``transition t2 enters the Halt state, and Halt has no outgoing transition'' is a model fact. Model facts can serve inconsistency issue detection at different levels: the state hierarchy, transitions, triggers, guards, and actions present in the source model are used to check L0 and L1 issues. Static analysis results such as path relations and reachability information are used to discover L2 issues.

\subsection{
Guidance: Candidate Generation and Semantic Review }\label{sec:b039}

Model facts describe the structural and behavioral characteristics of the source model, while determining whether these characteristics constitute inconsistencies requires consideration of the business description. For example, ``Halt has no outgoing transition'' constitutes an issue when the description requires the device to return to Idle after stopping, but conforms to the requirements if the description allows the device to stay in Halt after stopping. To facilitate this judgment process, iFAGE provides guidance $G$, which guides LLM to generate candidates from structural and behavioral perspectives separately and to conduct semantic review.

During candidate generation, issues at different levels require consideration of different model facts, while, as Section~\ref{sec:b142} shows, an LLM generating candidates in a single pass tends to focus on surface and local issues. Therefore, following $G$, iFAGE guides LLM, i.e. $f_r(d,m,F,G)$, to use the business description $d$, source model $m$, and model facts $F$ to generate two groups of candidates in two stages. Structural candidates check the local definitions of model elements and structure against the description, corresponding to L0 and L1 issues. Behavioral candidates compare the required behavior with state sequences, event triggers, and transition guards in the model to identify potential conflicts across transitions, corresponding to L2 issues. For example, suppose the business description requires the device to return to Idle after stopping. The LLM compares this requirement with the fact that Halt has no outgoing transition and proposes the behavioral candidate ``Cannot return to Idle after Stop''. It also proposes the structural candidate ``The stopping transition is not triggered by Stop''.

During semantic review, $G$ requires an LLM to use the business description, model evidence, and available execution results to determine whether the source model violates the description underlying a candidate and whether a reasonable alternative interpretation satisfies that description. The 12 checks in Table~\ref{tab:b052} realize $f_e$: iFAGE uses LLM to choose applicable checks from Table~\ref{tab:b052} for the candidates as described in Section~\ref{sec:b047}, and semantic review, i.e., $f_g$, assesses whether the issue stated in a candidate agrees with the checked model properties.

\subsection{
Execution: Checking Candidates }\label{sec:b047}

Candidates generated by LLM may misinterpret the source model because of hallucinations even with the guidance, as reported in empirical studies of LLMs for modeling~\cite{wang2025,mcet}. For example, the structural candidate above claims that the stop transition is not triggered by Stop, whereas the trigger of that transition is exactly the event Stop. Therefore, the candidates need to be checked against the relevant model properties. For simulation and model checking, the source model $m$ is converted into an executable model that supports event simulation and state changes but excludes concurrent and timed behavior. Eventually, 12 checks are proposed to realize $f_e$ defined in Section~\ref{sec:b016}, as shown in Table~\ref{tab:b052}, with graph analysis, discrete simulation, and model checking techniques~\cite{baier_katoen,stateflow,sismic,scxml,cocosim}. For each candidate, the LLM determines which checks in Table~\ref{tab:b052}, if any, apply. When a check applies, iFAGE adds its result to the candidate as evidence.

\begin{table}[!t]
\caption{
The 12 checks verify structural, path-relation, event-trace, and configuration-progress properties, respectively. }
\label{tab:b052}
\setlength{\tabcolsep}{4pt} \begin{tabularx}{\linewidth}{>{\hsize=0.520000\hsize\linewidth=\hsize\raggedright\arraybackslash}X>{\hsize=1.480000\hsize\linewidth=\hsize\raggedright\arraybackslash}X}
\toprule
Check & Property to be verified
\\
\midrule
Element existence & Whether the specified states, events, or transitions exist in source model~\cite{uml251}.
\\
Transition existence & Whether a transition exists between two states~\cite{uml251}.
\\
Trigger set & Whether the trigger events of a transition match the expression in business description~\cite{uml251,heimdahl}.
\\
Action attachment & Whether an action is attached to the required state and its entry, do, or exit phase~\cite{uml251}.
\\
Guard representation & Whether a transition guard matches the required condition specified in business description~\cite{uml251}.
\\
Path existence & Whether a target state can be reached from a start state~\cite{baier_katoen}.
\\
Bounded inevitability & Whether all runs from the initial state reach the target within the bound number of steps~\cite{uppaal,biere2006}.
\\
Coreachability & Whether a marked state can be reached from every reachable state~\cite{fabian1998,mohajerani2016}.
\\
Event consumption & Whether a given event triggers some transition successfully~\cite{uml251,heimdahl}.
\\
Post-event state & Whether, after a specific event, the model enters into and remains in the specified state~\cite{uml251,dwyer}.
\\
State persistence & Whether the specified state remains active throughout a scope of execution under a given event sequence~\cite{dwyer}.
\\
One-step progress & Whether, under the initial variable values, the model can exit or terminate from reachable simple state via one transition~\cite{uppaal,uml_survey}.
\\
\bottomrule
\end{tabularx}
\end{table}

As shown in Table~\ref{tab:b052}, each check uses the relevant model objects and parameters and returns true, false, or unknown according to whether the checked property holds, fails, or cannot be decided within the scope of the check~\cite{iso9646}. The check result, together with the check objects and parameters, forms a check record, i.e. an execution result in $E$. A true result rules out the candidate, while candidates with false or unknown results and those without applicable checks proceed to semantic review.

\subsection{
Semantic Review and Report Formation }\label{sec:b248}

A false result only indicates that the checked model property does not hold. Therefore, following the judgment rules in $G$, the execution results $E$ need to be investigated with the business description in semantic review, i.e., $f_g$ to determine the validity of inconsistency. For example, the check on the path from Halt to Idle, which corresponds to the behavioral candidate above, returns false, which only indicates that the model contains no such path. It constitutes an inconsistency only when the requirement in the description that the device returns to Idle after stopping is taken into account. During semantic review, iFAGE uses the business description, model facts, and available check records to assess whether the issue stated in each candidate agrees with the relevant model objects and checked properties. Then, it further considers whether there are reasonable interpretations of the business description or source model that might invalidate the reviewed inconsistency~\cite{pollock,sei_defeaters}. A reasonable interpretation must be consistent with both the explicit requirements and the facts of the source model. Accordingly, each candidate is assigned a Defect Status (D) by semantic review: D2 indicates that the inconsistency derived has clear support and no reasonable interpretation invalidates it. D1 indicates that the inconsistency has clear support but a reasonable alternative interpretation allows the model to satisfy the business description. D0 indicates that there is no clear evidence supporting the inconsistency and there are clear interpretations invalidating the inconsistency. 

Before generating inconsistency report, iFAGE evaluates the Witness Completeness Level W, as defined in Section~\ref{sec:b016}, for each candidate based on execution results $E$ and the problematic model elements. A candidate without applicable check or with an unknown check result has a Witness Completeness Level of W1. If the problematic model elements are all from the source model $m$ and the applicable checks have the results of false, the candidate can be evaluated with W2. An inconsistency report will be generated according to five-tuple definition in Section~\ref{sec:b016} for each candidate with Defect Status D1 or D2 and Witness Completeness Level W1 or W2. 

%% file: sections/04-related-work.en.tex
\section{
Related Work }\label{sec:b063}

\textbf{Requirements-model consistency checking. } Prior work uses structured requirements, rule-based checks, and semantic comparison to identify inconsistencies between requirements and models. Li and Zheng use business objects to link use-case specifications with activity diagrams and state machines, checking the correspondence and relative order of the relevant objects and actions~\cite{li_zheng}. MCeT checks sequence diagrams directly against natural-language requirements from three perspectives: the entire diagram, messages and participants, and individual requirements, and reduces false positives through cross-checking~\cite{mcet}. These studies show that consistency checking requires both establishing links between requirements and model elements and conducting necessary checks and reviews based on the established links.

In cross-view consistency checking, Sultan et al. use LLMs to compare multiple SysML diagrams, and their subsequent work further uses dependency graph analysis to check whether a design model reflects the logical dependencies among use cases~\cite{sultan2024,sultan}.
 iFAGE focuses on behavioral inconsistencies between natural-language business description and the corresponding state machine, particularly with the consideration of cross-transitional behavior.

\textbf{State machine generation and revision. } Generating and revising state machines also require identifying the issues between a model and its requirements and determining how to revise the model, which is closely related to inconsistency discovery. Prior work supports LLMs in constructing state machines through stepwise generation, additional prompt information, and feedback-based revision. Abdulkarim et al. organize generation steps by state machine components and events, respectively, using intermediate results to progressively construct complete models~\cite{structure_event}. When generating SysML behavior models, Wang et al. retrieve PlantUML format and SysML specification text as prompt context and add issues identified by checks and the associated rules to subsequent prompts to guide model regeneration~\cite{wang2025}. King and Vyatkin incorporate controller constraints derived from STPA into prompts to revise finite-state machines over successive iterations~\cite{king_vyatkin}.

These studies use stepwise processing and additional information to support model generation and guide model revision through feedback or constraints.
 iFAGE instead discovers inconsistencies through staged candidate generation, executable checks, and semantic review, and its reports, together with their evidence, can support such revision.

\textbf{Requirements formalization and model verification. } Model verification can also discover inconsistencies between requirements and models. Prior work provides methods for property specification and synthesis to make requirements amenable to checking by analysis tools. Dwyer et al. catalog common property patterns for finite-state verification~\cite{dwyer}. FRET defines semantics for requirements expressed in restricted natural language and translates them into temporal logic formulas~\cite{fret}. Estivill-Castro and Hexel further use LLMs to translate natural-language requirements into structured property specifications and then into syntax accepted ones by using multiple model checkers for the verification of logic-labeled finite-state machines~\cite{estivill}.

For model analysis, Hilken et al. catalog structural and behavioral verification tasks for UML/OCL models, including consistency, reachability, and executability~\cite{hilken}. Liu et al. extract domain properties and constraints from requirements and models, align their correspondence through an ontology, and then use SMT solving to check whether these constraints can be jointly satisfied~\cite{liu}.
 These approaches need requirements that are fine-grained and precise enough to be specified as properties before checking. iFAGE instead chooses applicable checks only for the model properties involved in candidates and realizes them with graph analysis, discrete simulation, and model checking.

%% file: sections/05-study-design.en.tex
\section{
Experimental Design
}\label{sec:b072}

This section introduces the experimental design, using precision and recall to evaluate the improvements over LLM by iFAGE in inconsistency discovery. Among the methods reviewed in Section~\ref{sec:b063}, we found none that could perform this task on the same inputs without adaptation. For our baseline, we therefore ask the same LLM to identify inconsistencies directly from $d$ and $m$ in a single prompt, without $F$, $G$, or $E$. The following four research questions (RQs) are defined to evaluate the overall effectiveness of iFAGE, and how facts $F$, guidance $G$ and executions $E$ contribute to iFAGE:

\begin{itemize}
\item
\textbf{RQ1: Overall effectiveness.
}Compared with direct discovery using the same LLM, what improvements does iFAGE achieve in the precision and recall of inconsistency discovery?
\item
\textbf{RQ2: Role of facts.
}How do the extracted model facts affect the effectiveness of iFAGE?
\item
\textbf{RQ3: Role of guidance.
}How does guidance affect the effectiveness of iFAGE?
\item
\textbf{RQ4: Role of execution.
}How does execution feedback affect the effectiveness of iFAGE?
\end{itemize}

\subsection{
Dataset and Reference Issues
}\label{sec:b077}

We use the state machine models and corresponding business descriptions published in Wang et al.'s empirical study~\cite{wang2025,plantuml} as our experimental dataset.
The dataset contains 9 business descriptions, each paired with six state machine models in PlantUML (generated by six different LLMs), yielding 54 input pairs.
The business descriptions and state machine models cover multiple control scenarios that are often present in industry applications.
The state machine models vary in size from 4 to 29 transitions.
Table~\ref{tab:b511} summarizes the business description size (number of words), source model size, and reference issue distribution in the three levels.

We annotate the known issues in the state machine models for evaluating the precision and recall of inconsistency discovery by iFAGE.
Two PhD students independently annotate the issues, and a third PhD student resolves disagreements.
For each reference issue, we record the issue statement and the corresponding evidence from the business description and source model, and annotate the Defect Status D, issue level L, and the reasons for these judgments.
We annotate 145 reference issues in total: 70 L0 issues, 36 L1 issues, and 39 L2 issues.
Table~\ref{tab:b511} summarizes the dataset by its nine business descriptions.
The column \#Words gives the number of words in each business description. \#States and \#Transitions measure the ranges of number of states and number of transitions across the six corresponding source models. The column \#Issues(L0/L1/L2) lists the total numbers of reference issues at each level present in the six source models.

\begin{table}[!t]
\caption{
\textbf{Statistics of the dataset}
}
\label{tab:b511}
\setlength{\tabcolsep}{1.5pt}
\begin{tabularx}{\linewidth}{@{}>{\raggedright\arraybackslash}Xllll@{}}
\toprule
Case
 &
\#Words
 &
\#States
 &
\#Transitions
 &
\#Issues(L0/L1/L2)
\\
\midrule
High-level driving module
 &
65
 &
4--5
 &
6--9
 &
12 / 6 / 2
\\
Base brake subsystem
 &
77
 &
4--5
 &
7--8
 &
0 / 0 / 4
\\
Pump control system
 &
87
 &
4--8
 &
4--14
 &
9 / 3 / 7
\\
Hybrid sport utility vehicle
 &
62
 &
5--9
 &
8--10
 &
4 / 0 / 1
\\
Train control subsystem
 &
216
 &
7--8
 &
7--13
 &
13 / 7 / 6
\\
Microwave oven control system
 &
227
 &
6--10
 &
15--19
 &
9 / 3 / 0
\\
UAV swarm combat system
 &
73
 &
4--9
 &
6--14
 &
5 / 7 / 3
\\
Collision avoidance subsystem
 &
43
 &
4--17
 &
6--16
 &
8 / 2 / 3
\\
Autonomous driving subsystem
 &
420
 &
15--17
 &
25--29
 &
10 / 8 / 13
\\
\bottomrule
\end{tabularx}
\end{table}

\subsection{
Experimental Setup
}\label{sec:b086}

To answer the four research questions, two groups of experiments are conducted: comparison experiments between iFAGE and the baselines, and ablation experiments on facts, guidance and executions. In the comparison experiments, the 54 input pairs are used with iFAGE and the baseline with the same LLM to evaluate how iFAGE improves the effectiveness over the baseline. The specific experimental settings are shown in Table~\ref{tab:b089}.

\begin{table*}[!htbp]
\caption{
Configurations to compare and their settings.
}
\label{tab:b089}
\begin{tabularx}{\linewidth}{>{\hsize=0.493333\hsize\linewidth=\hsize\raggedright\arraybackslash}X>{\hsize=1.506667\hsize\linewidth=\hsize\raggedright\arraybackslash}X}
\toprule
Configuration to Compare
 &
Setting
\\
\midrule
Baseline
 &
Generate inconsistency reports using the same LLM with a single prompt.
\\
iFAGE w/o Facts
 &
iFAGE omits model facts during candidate discovery but retains guidance, execution, and the final semantic review.
\\
iFAGE w/o Guidance
 &
iFAGE generates candidates in a single pass with model facts and uses check results for report selection, without guidance in candidate generation or semantic review.
\\
iFAGE w/o Execution
 &
iFAGE performs semantic review without execution feedback.
\\
\bottomrule
\end{tabularx}
\end{table*}

To examine whether the choice of LLM affects the effectiveness of iFAGE, the experiments were conducted with four LLMs, GPT-5.6 Luna~\cite{gpt56luna}, Claude Sonnet 5~\cite{sonnet5}, Qwen3.8-27B~\cite{qwen38}, and Muse-Glimmer-30B~\cite{muse}, hereafter referred to as Luna, Sonnet, Qwen, and Muse.
To reduce the impact of randomness of LLM on inconsistency uncovering, the experiments with iFAGE and baseline were run three times independently on the 54 input pairs.

In the ablation experiments, iFAGE w/o Facts (i.e. iFAGE without Facts) and iFAGE w/o Guidance (i.e. iFAGE without Guidance) both run three rounds and compare with iFAGE using the same LLM.
iFAGE w/o Execution (i.e. iFAGE without Execution) retains the candidates generated in each round and assesses whether they constitute inconsistencies without access to execution feedback.

\subsection{
Evaluation Method
}\label{sec:b094}

We compare the precision and recall of inconsistency discovery by the baseline, iFAGE, and its three ablation configurations.
Two PhD students independently assess the proposed inconsistencies against the business descriptions and source models and match them to reference issues. A third PhD student resolves disagreements. The three PhD students have similar technical backgrounds and experience using LLMs.
Table~\ref{tab:b520} details the assessment criteria.

\begin{table*}[!htbp]
\caption{
Inconsistency assessment and reference issue matching
}
\label{tab:b520}
\setlength{\tabcolsep}{4pt} \begin{tabularx}{\linewidth}{>{\hsize=0.500000\hsize\linewidth=\hsize\raggedright\arraybackslash}X>{\hsize=1.200000\hsize\linewidth=\hsize\raggedright\arraybackslash}X>{\hsize=2.000000\hsize\linewidth=\hsize\raggedright\arraybackslash}X>{\hsize=0.300000\hsize\linewidth=\hsize\raggedright\arraybackslash}X}
\toprule
Check
 &
Objects checked
 &
Criteria
 &
Method
\\
\midrule
The validity of model facts
 &
Model facts underlying the issue; source model
 &
Verify whether the stated model facts agree with the source model and identify factual errors.
 &
Manual
\\
The validity of inconsistencies
 &
Issue description and supporting evidence; business description; source model
 &
Assess defect status as defined in Section~\ref{sec:b248}. Treat D1 and D2 issues as true positives, and D0 issues and factual-error reports as false positives.
 &
Manual
\\
The matches to reference issues
 &
matched issues; reference issue set
 &
Determine whether the corresponding reference issue is fully identified.
 &
Manual
\\
\bottomrule
\end{tabularx}
\end{table*}

We evaluate Precision and Recall according to the results from experiments.
Precision is measured as the proportion of valid issues among all the proposed inconsistencies. We count D1 issues as valid because they require clarification by an engineer.
Recall is measured as the proportion of the reference issues that are correctly matched with the proposed issues.
Valid issues outside the reference set also contribute to Precision.

Let $N$ be the total number of inconsistencies proposed over the three rounds, $C$ the number of valid issues among them, $\mathcal{E}$ the set of 145 reference issues, and $H_j$ the set of reference issues correctly discovered in round $j$, then

\[\mathrm{Precision}=\frac{C}{N},\qquad\mathrm{Recall}=\frac{\sum_{j=1}^{3}|H_j|}{3|\mathcal{E}|}.\]

Precision is calculated over the outputs from the three rounds, and Recall is the mean one across the three rounds.
Recall at each level of inconsistency and each defect status is calculated using the corresponding reference subset. Only reference issues have level labels, so we cannot compute precision for L2.

To test the statistical significance of metric differences, we conduct two-sided paired permutation tests. The tests use the 54 input pairs as units, take the difference in the metric between the two configurations over the three runs as the test statistic, and randomly swap the results of the two configurations within each input pair in the permutation. The $p$-values of recall are computed exactly, and those of precision are estimated from 1,000,000 random swaps. The tests are performed separately for each LLM and for the results of the four LLMs combined, with $p < 0.05$ as the criterion for statistical significance~\cite{dror2018}. Spearman rank correlation coefficient \ensuremath{\rho} is used to investigate the association between input size and each metric.

%% file: sections/06-results.en.tex
\section{
Experimental Results and Analysis }\label{sec:b119}

This section answers the four research questions defined in Section~\ref{sec:b072}, with Table~\ref{tab:b632} comparing iFAGE with the baseline and Table~\ref{tab:b612} comparing the ablation configurations with iFAGE.

\subsection{
Answer to RQ1: Overall Effectiveness
}\label{sec:b120}

Table~\ref{tab:b632} shows that iFAGE significantly improves recall on each of the four LLMs. Overall recall rises from 46.6\% to 66.6\%. The baseline has lower L2 recall than L0 recall and L1 recall because discovering L2 issues usually requires checking behavioral effects that involve multiple states, transitions, and actions along event sequences, whereas the local relations involved in L1 issues are usually already explicit in the source model and the baseline can discover them directly, so the gain is limited. This also explains why iFAGE improves much more on L2 and L0 issues than on L1 issues. The gains over the baseline are concentrated in D2 issues, whose identification relies on model facts and execution results. Identifying D1 issues still depends largely on how the LLM interprets the business description.

\begin{table*}[!tp]
\caption{
Comparison between iFAGE and Baseline.
}
\label{tab:b632} \setlength{\tabcolsep}{1.5pt}
\begin{tabular*}{\linewidth}{@{}>{\raggedright\arraybackslash}p{1.3cm}l@{\extracolsep{\fill}}rrrrrrr@{}}
\toprule
LLM & Configuration & Precision & Recall & L0 Recall & L1 Recall & L2 Recall & D2 Recall & D1 Recall
\\
\midrule
\multirow{3}{=}{Luna} & Baseline & 403/512 (78.71\%) & 48.51\% & 50.00\% & 59.26\% & 35.90\% & 49.10\% & 47.44\%
\\
& iFAGE & 678/903 (75.08\%) & 67.59\% & 63.81\% & 63.89\% & 77.78\% & 70.25\% & 62.82\%
\\
& \ensuremath{\Delta} ($p$) & \ensuremath{-}3.63 (0.3373) & +19.08 (\textbf{< 0.0001}) & +13.81 (0.0715) & +4.63 (0.5164) & +41.88 (\textbf{0.0005}) & +21.15 (\textbf{0.0009}) & +15.38 (\textbf{0.0208})
\\
\cmidrule(lr){1-9}
\multirow{3}{=}{Sonnet} & Baseline & 382/715 (53.43\%) & 42.30\% & 39.05\% & 55.56\% & 35.90\% & 44.80\% & 37.82\%
\\
& iFAGE & 650/823 (78.98\%) & 61.84\% & 55.71\% & 55.56\% & 78.63\% & 67.03\% & 52.56\%
\\
& \ensuremath{\Delta} ($p$) & +25.55 (\textbf{< 0.0001}) & +19.54 (\textbf{< 0.0001}) & +16.67 (\textbf{0.0334}) & 0.00 (1.0000) & +42.74 (\textbf{0.0002}) & +22.22 (\textbf{0.0005}) & +14.74 (\textbf{0.0309})
\\
\cmidrule(lr){1-9}
\multirow{3}{=}{Qwen} & Baseline & 339/455 (74.51\%) & 46.67\% & 46.67\% & 54.63\% & 39.32\% & 49.82\% & 41.03\%
\\
& iFAGE & 781/958 (81.52\%) & 67.82\% & 72.86\% & 62.04\% & 64.10\% & 76.34\% & 52.56\%
\\
& \ensuremath{\Delta} ($p$) & +7.02 (0.0511) & +21.15 (\textbf{< 0.0001}) & +26.19 (\textbf{0.0004}) & +7.41 (0.4950) & +24.79 (\textbf{0.0414}) & +26.52 (\textbf{< 0.0001}) & +11.54 (0.2043)
\\
\cmidrule(lr){1-9}
\multirow{3}{=}{Muse} & Baseline & 477/681 (70.04\%) & 48.97\% & 51.43\% & 63.89\% & 30.77\% & 49.10\% & 48.72\%
\\
& iFAGE & 712/910 (78.24\%) & 69.20\% & 71.43\% & 70.37\% & 64.10\% & 78.49\% & 52.56\%
\\
& \ensuremath{\Delta} ($p$) & +8.20 (\textbf{0.0145}) & +20.23 (\textbf{0.0003}) & +20.00 (\textbf{0.0089}) & +6.48 (0.4794) & +33.33 (\textbf{0.0359}) & +29.39 (\textbf{0.0002}) & +3.85 (0.7120)
\\
\cmidrule(lr){1-9}
\multirow{3}{=}{Overall} & Baseline & 1601/2363 (67.75\%) & 46.61\% & 46.79\% & 58.33\% & 35.47\% & 48.21\% & 43.75\%
\\
& iFAGE & 2821/3594 (78.49\%) & 66.61\% & 65.95\% & 62.96\% & 71.15\% & 73.03\% & 55.13\%
\\
& \ensuremath{\Delta} ($p$) & +10.74 (\textbf{< 0.0001}) & +20.00 (\textbf{< 0.0001}) & +19.17 (\textbf{0.0032}) & +4.63 (0.4052) & +35.68 (\textbf{0.0012}) & +24.82 (\textbf{< 0.0001}) & +11.38 (0.0618)
\\
\bottomrule
\end{tabular*}
\end{table*}

The denominator N of the precision of iFAGE is much larger than that of the baseline, because iFAGE has a broader discovery scope. Across the four LLMs, iFAGE proposes 1,231 more inconsistencies and identifies 1,220 more valid issues than the baseline. Despite the larger number of proposed inconsistencies, both recall and precision improve significantly for the four LLMs combined. On Luna, however, precision drops by 3.63\%, although the decrease is not statistically significant. This drop reflects a rise in factual-error reports from 15 to 67, the largest increase among the four LLMs. Many of these reports attribute properties of the executable model to the source model. Execution feedback alone cannot catch these errors, as only semantic review checks such claims against the source model. For the four LLMs combined, precision is 57.0\% for iFAGE and 43.5\% for the baseline when only issues assessed as D2 by humans count as correct ($p<0.0001$).

\begin{figure}[!t]
\centering
\subfloat[L2 recall]{\includegraphics{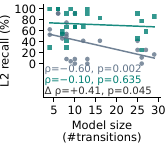}\label{fig:scale-a}}
\hfill
\subfloat[D2 recall]{\includegraphics{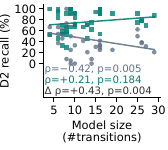}\label{fig:scale-b}}
\hfill
\subfloat[Correct reports]{\includegraphics{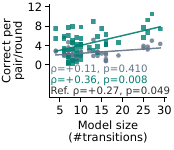}\label{fig:scale-c}}
\par
{\footnotesize \textcolor[HTML]{62758A}{$\bullet$} Baseline\quad \textcolor[HTML]{007F73}{$\blacksquare$} iFAGE\par}
\caption{
Recall and number of correct reports versus model size (number of transitions of the source model).
}
\label{fig:scale}
\end{figure}

We measure input size by the number of transitions in the source model, a metric commonly used for measuring UML statechart size~\cite{genero2003,cruzlemus2005}, and then investigate the relation between recall and size by the Spearman rank correlation test. Figure~\ref{fig:scale} shows that the improvement in L2 and D2 recall of iFAGE over the baseline increases significantly as the source model grows in size. As shown in Figures~\ref{fig:scale-a} and \ref{fig:scale-b}, the L2 and D2 recall of the baseline decreases significantly as the number of transitions increases, whereas neither correlation is significant for iFAGE. Detecting L2 issues often requires traversing multiple parts of the model along event sequences, which can become harder as the model grows in size. As shown in Figure~\ref{fig:scale-c}, the number of reference issues increases with the increasing number of transitions, and the number of correctly reported issues by iFAGE increases accordingly, while that of the baseline shows no such trend. In contrast, the recall of L0, L1, and D1 issues and the precision show no significant correlation with the number of transitions ($|\rho| \le 0.26$ and $p \ge 0.15$ for both iFAGE and the baseline), possibly because these issues involve a single element, local relations, or the interpretation of the business description.

These results show that the improvement of iFAGE over baseline comes mainly from the increased number of L0 and L2 issues, especially D2 issues. We observed these trends in models with 4--29 transitions. The analyses of L2 and D2 recall included 24 and 43 input pairs, respectively.

\subsection{
Answer to RQ2: Role of Facts
}\label{sec:b132}

\begin{figure}[!t]
\centering
\subfloat[w/o Facts]{\includegraphics{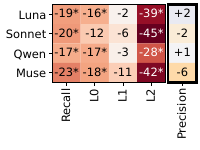}\label{fig:ablation-a}}
\hfill
\subfloat[w/o Guidance]{\includegraphics{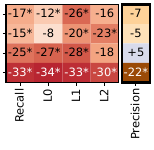}\label{fig:ablation-b}}
\hfill
\subfloat[w/o Execution]{\includegraphics{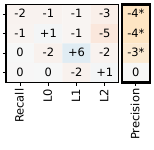}\label{fig:ablation-c}}
\par
{\footnotesize Differences in \% (w/o configuration minus iFAGE). * $p<0.05$ (paired permutation test).\par}
\caption{
Metric differences of the ablation configurations relative to iFAGE on each LLM.
}
\label{fig:ablation}
\end{figure}

Table~\ref{tab:b612} compares the three ablation configurations with iFAGE, and Figure~\ref{fig:ablation} gives the results of precision and recall on each LLM. Tables~\ref{tab:b632} and~\ref{tab:b612} show that removing model facts reduces overall recall to 47.2\%, close to the baseline of 46.6\%. The main reason is the number of L2 and L0 issues detected decreases while the number of L1 issues remains stable. Therefore, the recall improvement by iFAGE depends on model facts and is consistent across the four LLMs. The provided model facts explicitly capture state reachability, transition paths and other behavior information to facilitate LLM to propose candidates involving cross-transition behavior. For the same LLM, input pair and run, iFAGE w/o Facts missed 219 of the 333 L2 reference issue matches obtained by iFAGE (65.8\%). In 210 of these 219 cases (95.9\%), no report from iFAGE w/o Facts matched the issue, even when invalid reports were included.

\begin{table*}[!tp]
\caption{
Comparison between the ablation configurations and iFAGE.
}
\label{tab:b612} \setlength{\tabcolsep}{1.5pt}
\begin{tabular*}{\linewidth}{@{}>{\raggedright\arraybackslash}p{2.0cm}l@{\extracolsep{\fill}}rrrrrrr@{}}
\toprule
Configuration & & Precision & Recall & L0 Recall & L1 Recall & L2 Recall & D2 Recall & D1 Recall
\\
\midrule
iFAGE & Value & 78.5 & 66.6 & 66.0 & 63.0 & 71.2 & 73.0 & 55.1
\\
\cmidrule(lr){1-9}
\multirow{2}{=}{iFAGE w/o Facts} & Value & 77.2 & 47.2 & 50.1 & 57.4 & 32.5 & 51.7 & 39.1
\\
& \ensuremath{\Delta} ($p$) & \ensuremath{-}1.24 (0.5435) & \ensuremath{-}19.43 (\textbf{< 0.0001}) & \ensuremath{-}15.83 (\textbf{0.0001}) & \ensuremath{-}5.56 (0.0993) & \ensuremath{-}38.68 (\textbf{< 0.0001}) & \ensuremath{-}21.33 (\textbf{< 0.0001}) & \ensuremath{-}16.03 (\textbf{0.0003})
\\
\cmidrule(lr){1-9}
\multirow{2}{=}{iFAGE w/o Guidance} & Value & 70.4 & 44.4 & 45.8 & 36.1 & 49.4 & 53.0 & 29.0
\\
& \ensuremath{\Delta} ($p$) & \ensuremath{-}8.12 (\textbf{0.0020}) & \ensuremath{-}22.24 (\textbf{< 0.0001}) & \ensuremath{-}20.12 (\textbf{< 0.0001}) & \ensuremath{-}26.85 (\textbf{0.0001}) & \ensuremath{-}21.79 (\textbf{0.0149}) & \ensuremath{-}20.07 (\textbf{< 0.0001}) & \ensuremath{-}26.12 (\textbf{0.0001})
\\
\cmidrule(lr){1-9}
\multirow{2}{=}{iFAGE w/o Execution} & Value & 75.7 & 65.9 & 65.4 & 63.4 & 69.0 & 72.5 & 54.0
\\
& \ensuremath{\Delta} ($p$) & \ensuremath{-}2.76 (\textbf{0.0003}) & \ensuremath{-}0.75 (0.2802) & \ensuremath{-}0.60 (0.6394) & +0.46 (0.8184) & \ensuremath{-}2.14 (0.1631) & \ensuremath{-}0.54 (0.5632) & \ensuremath{-}1.12 (0.4162)
\\
\bottomrule
\end{tabular*}
\end{table*}

These results show that model facts extracted by iFAGE help the LLM detect cross-transition behavior issues (L2).

\subsection{
Answer to RQ3: Role of Guidance
}\label{sec:b142}

Without guidance, the overall recall by iFAGE w/o Guidance is comparable to the baseline, but the issues detected are quite different from the ones detected by iFAGE w/o Facts. As Tables~\ref{tab:b632} and~\ref{tab:b612} show, removing guidance brings L1 recall below the baseline. L2 recall drops but remains above the baseline, and D1 recall decreases more than D2 recall. As we observed in answering RQ1, the L1 and D1 recall of iFAGE over the four LLMs show no significant change compared with the baseline, while both fall below the baseline without guidance, so we can infer that the role of guidance is not to improve the discovery of these issues but to avoid missing them after facts are introduced. Facts and guidance therefore play different roles, with facts helping to detect cross-transition behavior issues and guidance helping to retain local-relation issues and issues requiring interpretation.

\begin{figure}[!t]
\centering
\subfloat[Composition]{\includegraphics{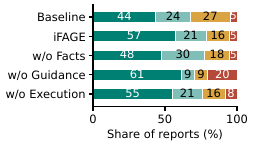}\label{fig:review-a}}
\hfill
\subfloat[Review vs. human]{\includegraphics{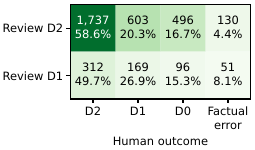}\label{fig:review-b}}
\par
{\footnotesize \textcolor[HTML]{007F73}{$\blacksquare$} Correct, D2\quad \textcolor[HTML]{7FBFB8}{$\blacksquare$} Correct, D1\quad \textcolor[HTML]{D9A441}{$\blacksquare$} D0\quad \textcolor[HTML]{B5493A}{$\blacksquare$} Factual error\par} {\footnotesize Ratio of reports over the four LLMs.\par}
\caption{
Composition of reports of each configuration and semantic review results.
}
\label{fig:review}
\end{figure}

Guidance also intercepts incorrect statements about the model. Figure~\ref{fig:review-a} shows that removing guidance raises the ratio of factual-error reports up to about four times, i.e. from 5\% to 20\%. Staged generation also produces more candidates that require interpretation, which raises the proportion of D0 reports. The effect on factual-error reports is larger than that on D0 reports, so the precision of iFAGE is significantly higher than that of iFAGE w/o Guidance over the four LLMs. As Figure~\ref{fig:ablation} shows, precision is higher with guidance on Luna, Sonnet, and Muse and lower on Qwen. Only the difference on Muse is significant. For the four LLMs combined, counting only D2 issues as correct gives higher precision without guidance (61.3\% vs.\ 57.0\%), but the difference is not significant ($\Delta=+4.29$, $p=0.0847$).

In addition, Figure~\ref{fig:review-b} shows that the Defect Status decided by semantic review corresponds only weakly to the human assessment. Human assessors assigned D2 to 58.6\% of the reports labeled D2 by semantic review. Of the reports labeled D1 by semantic review, humans classified 26.9\% as D1 and 49.7\% as D2. Review can intercept incorrect statements about the model, but distinguishing the strength of the evidence remains difficult. Since identifying D0 issues requires interpreting the business description, some D0 issues introduced by staged generation remain in the output.

These results show that guidance keeps local-relation issues and issues requiring interpretation from being lost, and intercepts incorrect statements about the model through semantic review.

\subsection{
Answer to RQ4: Role of Execution
}\label{sec:b151}

\begin{figure}[!t]
\centering
\subfloat[Changed reports]{\includegraphics{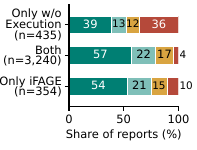}\label{fig:execution-a}}
\hfill
\subfloat[By witness level]{\includegraphics{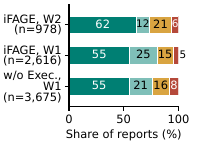}\label{fig:execution-b}}
\hfill
\subfloat[Ratio by Issue Level]{\includegraphics{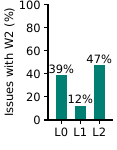}\label{fig:execution-c}}
\par
{\footnotesize \textcolor[HTML]{007F73}{$\blacksquare$} Correct, D2\quad \textcolor[HTML]{7FBFB8}{$\blacksquare$} Correct, D1\quad \textcolor[HTML]{D9A441}{$\blacksquare$} D0\quad \textcolor[HTML]{B5493A}{$\blacksquare$} Factual error\par}
\caption{
Effect of execution feedback on the report set and on W2 reports.
}
\label{fig:execution}
\end{figure}

Table~\ref{tab:b612} and Figure~\ref{fig:ablation} show that removing execution feedback has little effect on overall recall or on recall by issue level or defect status. Precision falls significantly both overall and on three individual LLMs (Luna, Sonnet, and Qwen). The role of execution feedback is to filter invalid reports, not to discover new inconsistencies. As Figure~\ref{fig:execution-a} shows, iFAGE and iFAGE w/o Execution produce 3,240 reports in common. Of the 435 reports unique to iFAGE w/o Execution, 47.8\% are invalid and 35.6\% contain factual errors, whereas only 25.1\% of the 354 reports unique to iFAGE are invalid. Execution feedback therefore replaces a set of reports with a higher error rate by the ones with a lower error rate. We can also find that recall is almost unaffected, since the reference issues matched only by iFAGE (59) and those matched only by iFAGE w/o Execution (46) nearly offset each other. The numbers of candidates rejected by check results are 50, 39, 22, and 19 for Luna, Sonnet, Qwen, and Muse, respectively.

Another role of execution feedback is therefore to add more indicative evidence to raise the witness completeness level to W2. Without executed checks, all reports of iFAGE w/o Execution remain W1. Figure~\ref{fig:execution-b} shows that W2 reports are fewer than W1 reports and have a higher proportion of D0 issues. A check that returns false only shows that a model property does not hold, and whether the business description requires that property still needs interpretation. Compared with W1 reports, W2 reports have a higher proportion of D2 issues but a lower combined proportion of D1 and D2 issues. In addition, a report of W2 does not guarantee correct statements about the model either, since there are some factual-error reports labelled with W2, but the ratio is close to that of W1 reports. Therefore, incorrect statements about the source model must be intercepted by semantic review. As shown in Figure~\ref{fig:execution-c}, L2 and L0 issues are more often supported by W2 reports than L1 issues, because L1 issues focusing on the inconsistency of local relations often do not need executable checks.

These results show that execution feedback improves precision by filtering out the reports with high error rate, without introducing new inconsistency candidates.

%% file: sections/07-discussion.en.tex
\section{
Discussions }\label{sec:b169}

Candidate generation sets an upper bound on recall, while candidate selection determines precision. Facts and guidance shape the set of candidates the LLM proposes. Subsequent checks and semantic review determine which candidates to retain. During selection, execution feedback works on model-level properties and review provides interpretation of business description. Execution feedback filters out the candidates rejected by check results, whereas the Defect Status decided by semantic review corresponds only weakly to the human assessment, and D0 issues remain in the output.

The advantage of iFAGE over the baseline lies in uncovering issues by reasoning along event sequences. In our experiments, baseline L2 and D2 recall fell as the number of transitions increased. In contrast, iFAGE shows no significant gain over the baseline on D1 issues, which depend on interpreting the business description, and on L1 issues, whose local relations are already explicit in the source model.

Whether a report is classified as D0 or D1 depends largely on how the business description is interpreted. Semantic review therefore needs to consider alternative interpretations and reason about the logic expressed in the description.

%% file: sections/08-threats.en.tex
\section{
Limitations and Future Work }\label{sec:b173}

The current evaluation covers nine business descriptions and their LLM-generated state machines, and the effectiveness of iFAGE on human-designed industrial models remains to be examined, since we have not found a publicly available data set that pairs industrial state machine models with their business descriptions.
 We excluded one case because our executable model supports neither concurrency nor timing. We have not established that conversion preserves source model semantics. We did not independently validate the LLM's choice of checks and parameters.
 The evaluation of behavioral inconsistencies involving variable updates and complex guard conditions is limited, since none of the 39 L2 reference issues centers on variable updates or guard conditions.

Reference issue annotation and inconsistency assessment depend on the interpretation of natural-language business descriptions.
 Implicit requirements and legitimate design choices may admit different interpretations, which in turn affect which behaviors are considered inconsistent.
 This paper uses independent review and arbitration of disagreements to reach consistent assessments, but the evaluation results remain affected by the interpretations adopted. The coverage of the reference issue set also affects how recall characterizes the scope of discovery.

Future work will cover more scenarios and larger, manually designed industrial models. We will study interactions between orthogonal regions, timing constraints, variable updates, and complex guards.
 To address the limit that candidate generation places on the upper bound of recall, we will also explore using execution feedback to guide candidate generation and examine whether it can bring new issue candidates. We also plan to compare iFAGE with LLM-based agents that use tools.

%% file: sections/09-conclusion.en.tex
\section{
Conclusion }\label{sec:b177}

This paper proposes iFAGE, an agent harness that supports LLMs with model facts, guidance, and execution to discover inconsistencies between natural-language business description and the corresponding state machine, with a focus on cross-transition behavior within a single region.
 Experiments on 54 input pairs and four LLMs show that, compared with direct discovery by the same LLM, iFAGE increases L2 recall by 24.79--42.74\% and improves precision by 7.02--25.55\% on three of the four LLMs.
 This paper also provides evaluation materials containing 145 reference issues manually annotated by doctoral students.

The three comparisons further show that model facts help LLMs propose cross-transition behavior issues, guidance keeps local-relation issues and intercepts incorrect statements about the model, and execution feedback filters reports, improving precision without enlarging the discovery scope.

%% file: sections/10-data-availability.en.tex
\section{
Data Availability }\label{sec:b179}

Our XLSX dataset\footnote{\url{https://zenodo.org/records/25019962}} (\href{https://doi.org/10.5281/zenodo.25019962}{doi:10.5281/zenodo.25019962}) contains 54 description--model pairs from Wang et al.~\cite{wang2025} and 145 manually annotated reference issues with rationales.